\documentclass[twocolumn]{aastex701}

\usepackage{graphicx}
\usepackage{amsmath,amssymb}
\usepackage{color}
\usepackage{units}
\usepackage{hyperref}
\usepackage{gensymb}
\usepackage{wrapfig,lipsum,booktabs}
\newcommand\um{$\,\rm{\mu}$m}
\newcommand\Lsun{L$_{\rm \odot}$}
\newcommand\Msun{M$_{\rm \odot}$}

\newcommand{\Hb}{H$\beta$}

\newcommand{\Ha}{H$\alpha$}

\newcommand{\Nii}{[N\textsc{ii}]}
\newcommand{\Sii}{[S\textsc{ii}]}

\newcommand{\Oiii}{[O\textsc{iii}]}

\newcommand\Msunyr{M$_{\rm \odot}$\,yr$^{-1}$}

\begin{document}

\title{An Ultra Infrared-Luminous, Optically-Extended Galactic Ring Candidate at $z=4.05$}

\author[0000-0003-3881-1397]{Olivia R. Cooper}\altaffiliation{NSF Astronomy and Astrophysics Postdoctoral Fellow}
\affiliation{Department for Astrophysical \& Planetary Science, University of Colorado, Boulder, CO 80309, USA}
\email[show]{olivia.cooper@colorado.edu}

\author[0009-0009-9848-3074]{Naadiyah Jagga}
\affiliation{Department of Physics and Astronomy, York University, 4700 Keele St., Toronto, Ontario, M3J 1P3, Canada}
\email{jagga@yorku.ca}

\author[0000-0002-2446-8770]{Ian McConachie}
\affiliation{Observatories of the Carnegie Institution for Science, 813 Santa Barbara Street, Pasadena, CA 91101, USA}
\affiliation{Department of Astronomy, University of Wisconsin-Madison, 475 N. Charter St., Madison, WI 53706 USA}
\email{imcconachie@carnegiescience.edu}

\author[0000-0002-1714-1905]{Katherine A. Suess}
\affiliation{Department for Astrophysical \& Planetary Science, University of Colorado, Boulder, CO 80309, USA}
\email{wren.suess@colorado.edu}

\author[0000-0002-9330-9108]{Adam Muzzin}
\affiliation{Department of Physics and Astronomy, York University, 4700 Keele St., Toronto, Ontario, M3J 1P3, Canada}
\email{muzzin@yorku.ca}

\author[0000-0001-9002-3502]{Danilo Marchesini}
\affiliation{Department of Physics and Astronomy, Tufts University, 574 Boston Avenue, Suite 304, Medford, MA 02155, USA}
\email{danilo.marchesini@tufts.edu}

\author[0000-0002-6265-2675]{Luke Robbins}
\affiliation{Tufts University, 419 Boston Avenue, Medford, MA 02155, USA}
\email{andrew.robbins@tufts.edu}

\author[0000-0002-8909-8782]{Stacey Alberts}
\affiliation{AURA for the European Space Agency (ESA), Space Telescope Science Institute, 3700 San Martin Dr., Baltimore, MD 21218, USA}
\email{salberts@stsci.edu}

\author[0000-0003-3983-5438]{Yoshihisa Asada}
\thanks{Dunlap Fellow}
\affiliation{David A. Dunlap Department of Astronomy \& Astrophysics, University of Toronto, 50 St. George Street, Toronto, ON M5S 3H4, Canada}
\affiliation{Waseda Research Institute for Science and Engineering, Faculty of Science and Engineering, Waseda University, 3-4-1 Okubo, Shinjuku, Tokyo 169-8555, Japan}
\email{yoshi.asada@utoronto.ca}

\author[0000-0003-2680-005X]{Gabriel Brammer}
\affiliation{Cosmic Dawn Center (DAWN), Copenhagen, Denmark}
\affiliation{Niels Bohr Institute, University of Copenhagen, Jagtvej 128, DK-2200 Copenhagen N, Denmark}
\email{gabriel.brammer@nbi.ku.dk}

\author[0000-0002-3952-8588]{Leindert Boogaard}
\affiliation{Leiden Observatory, Leiden University, PO Box 9513, NL-2300 RA Leiden, The Netherlands}
\email{boogaard@strw.leidenuniv.nl}

\author[0000-0003-3382-1051]{Lais Borbolato}
\affiliation{Universidade de S\~ao Paulo, Instituto de Astronomia, Geof\'isica e Ci\^encias Atmosf\'ericas, Departamento de Astronomia, \\ SP 05508-090, S\~ao Paulo, Brasil}
\affiliation{Department of Physics and Astronomy, York University, 4700 Keele St., Toronto, Ontario, M3J 1P3, Canada}
\email{laisborbolato@usp.br}

\author[0000-0001-9978-2601]{Aidan P. Cloonan}\thanks{NSF Graduate Research Fellow}
\affiliation{Department of Astronomy, University of Massachusetts, Amherst, MA 01003, USA}
\email{apcloonan@umass.edu}

\author[0000-0002-7031-2865]{Sam E. Cutler}
\affiliation{Department of Physics and Astronomy, Tufts University, 574 Boston Avenue, Suite 304, Medford, MA 02155, USA}
\email{sam.cutler@tufts.edu}

\author[0000-0002-2380-9801]{Anna de Graaff}
\affiliation{Max-Planck-Institut für Astronomie, Königstuhl 17, D-69117, Heidelberg, Germany}
\email{degraaff@mpia.de}

\author[0000-0001-6003-0541]{Ben Forrest}
\affiliation{Department for Astrophysical \& Planetary Science, University of Colorado, Boulder, CO 80309, USA}
\affiliation{Department of Physics \& Astronomy, University of California Davis One Shields Ave, Davis, CA 95616, USA}
\email{ben.forrest@colorado.edu}

\author[0000-0003-0205-9826]{Rashmi Gottumukkala}
\affiliation{Cosmic Dawn Center (DAWN)}
\affiliation{Niels Bohr Institute, University of Copenhagen, Jagtvej 128, DK-2200, Copenhagen N, Denmark}
\email{rashmi.gottumukkala@gmail.com}

\author[0000-0002-5612-3427]{Jenny E. Greene}
\affiliation{Department of Astrophysical Sciences, Princeton University, 4 Ivy Lane, Princeton, NJ 08544, USA}
\email{jgreene@astro.princeton.edu}

\author[0000-0002-3301-3321]{Michaela Hirschmann}
\affiliation{Institute of Physics, Laboratory for Galaxy Evolution, Ecole Polytechnique Federale de Lausanne, Observatoire de Sauverny, Chemin Pegasi 51, 1290 Versoix, Switzerland}
\email{michaela.hirschmann@epfl.ch}

\author[0000-0002-2057-5376]{Ivo Labb\'e}
\affiliation{Centre for Astrophysics and Supercomputing, Swinburne University of Technology, Melbourne, VIC 3122, Australia}
\email{ivolabbe@gmail.com}

\author[0000-0001-6755-1315]{Joel Leja}
\affiliation{Department of Astronomy \& Astrophysics, The Pennsylvania State University, University Park, PA 16802, USA}
\affiliation{Institute for Computational \& Data Sciences, The Pennsylvania State University, University Park, PA 16802, USA}
\affiliation{Institute for Gravitation and the Cosmos, The Pennsylvania State University, University Park, PA 16802, USA}
\email{joel.leja@psu.edu}

\author[0000-0002-6149-8178]{Jed McKinney}
\altaffiliation{NASA Hubble Fellow}
\affiliation{Department of Astronomy, The University of Texas at Austin, Austin, TX, USA}
\email{jed.mckinney.astro@gmail.com}

\author[0000-0003-3243-9969]{Nicholas S. Martis}
\affiliation{University of Ljubljana, Faculty of Mathematics and Physics, Jadranska ulica 19, SI-1000 Ljubljana, Slovenia}
\email{nicholas.martis@fmf.uni-lj.si}

\author[0000-0001-8367-6265]{Tim B. Miller}
\affiliation{Center for Interdisciplinary Exploration and Research in Astrophysics (CIERA), Northwestern University, 1800 Sherman Ave, Evanston, IL 60201, USA}
\email{timothy.miller@northwestern.edu}

\author[0000-0001-7300-9450]{Ikki Mitsuhashi}
\affiliation{Department for Astrophysical \& Planetary Science, University of Colorado, Boulder, CO 80309, USA}
\email{ikki0913astr@gmail.com}

\author[0009-0009-2307-2350]{Katherine Myers}
\affiliation{Department of Physics and Astronomy, York University, 4700 Keele St., Toronto, Ontario, M3J 1P3, Canada}
\email{kjmyers@yorku.ca}

\author[0000-0003-2804-0648]{Themiya Nanayakkara}
\affiliation{Centre for Astrophysics and Supercomputing, Swinburne University of Technology, Melbourne, VIC 3122, Australia}
\email{themiyananayakkara@gmail.com}

\author[0000-0002-9651-5716]{Richard Pan}
\affiliation{Department of Physics and Astronomy, Tufts University, 574 Boston Avenue, Medford, MA 02155, USA}
\email{richard.pan@tufts.edu}

\author[0000-0001-8592-2706]{Alexandra Pope}
\affiliation{Department of Astronomy, University of Massachusetts, Amherst, MA 01003, USA}
\email{pope@astro.umass.edu}

\author[0000-0002-1917-1200]{Anna Sajina}
\affiliation{Department of Physics and Astronomy, Tufts University, 574 Boston Avenue, Suite 304, Medford, MA 02155, USA}
\email{annie.sajina@gmail.com}

\author[0000-0001-8830-2166]{Ghassan T. E. Sarrouh}
\affiliation{Department of Physics and Astronomy, York University, 4700 Keele St., Toronto, Ontario, M3J 1P3, Canada}
\email{gsarrouh@yorku.ca}

\author[0000-0003-4075-7393]{David J. Setton}\altaffiliation{NASA Hubble Fellow}
\affiliation{The William H. Miller III Department of Physics and Astronomy, The Johns Hopkins University, Baltimore, MD 21218}
\email{davidsetton@jhu.edu}

\author[0000-0003-1078-9706]{Monu Sharma}
\affiliation{Departament d'Astronomia i Astrofisica, Universitat de Valencia, C. Dr. Moliner 50, E-46100 Burjassot, Valencia, Spain}
\email{mnushv@gmail.com}

\author[0000-0001-7768-5309]{Mauro Stefanon}
\affiliation{Departament d'Astronomia i Astrofisica, Universitat de Valencia, C. Dr. Moliner 50, E-46100 Burjassot, Valencia, Spain}
\affiliation{Unidad Asociada CSIC ``Grupo de Astrofisica Extragalactica y Cosmologi'' (Instituto de Fisica de Cantabria - Universitat de Valencia)}
\email{mauro.stefanon@uv.es}

\author[0009-0002-2209-4813]{Edgar P. Vidal}
\affiliation{Department of Physics and Astronomy, Tufts University, 574 Boston Avenue, Suite 304, Medford, MA 02155, USA}
\email{edgar.vidal@tufts.edu} 

\author[0000-0001-7160-3632]{Katherine E. Whitaker}
\affiliation{Cosmic Dawn Center (DAWN), Copenhagen, Denmark}
\affiliation{Department of Astronomy, University of Massachusetts, Amherst, MA 01003, USA}
\email{kwhitaker@astro.umass.edu}

\author[0000-0002-4201-7367]{Chris J. Willott}
\affiliation{National Research Council of Canada, Herzberg Astronomy \& Astrophysics Research Centre, 5071 West Saanich Road, Victoria, BC, V9E 2E7, Canada}
\email{chris.willott@nrc.ca}

\begin{abstract}

Most of the stars in the Universe formed behind dust, yet the assembly pathways of their dust-obscured galaxy hosts remain largely unconstrained, especially in the first few billion years. Here, we present analysis of multiwavelength imaging and NIRSpec spectra for RUBIES-166691, a known submillimeter galaxy (SMG) at $z=4.0497$ in the UDS field. RUBIES-166691 is among the most massive galaxies observed at its epoch ($\gtrsim10^{11}$\,\Msun), with an inferred baryonic conversion efficiency of $\sim20$\%. Despite the rich data available, large uncertainties in total stellar mass remain, driven by a lack of robust constraints on the star formation history. The galaxy is one of the most optically-extended high-redshift SMGs known, and has a distinct clumpy ring-like structure, evident from both morphological and spatially resolved spectrophotometric modeling. Through this resolved analysis, we find that while most of its mass is centrally concentrated, nearly half of its star formation is hosted in the outer ring. The galaxy's structure may indicate either resonance processes (generating spiral arms or a bar-driven ring), or a geometrically-specific merger (generating a collisional ring). We explore these possibilities and find tentative kinematic evidence supporting the collisional ring scenario. In either case, this is among the first evidence for galactic rings driving early SMG assembly, and if confirmed kinematically, RUBIES-166691 represents the highest redshift collisional ring observed to-date.

\end{abstract}


\section{Introduction}

The assembly of submillimeter galaxies \citep*[SMGs;][]{2014casey,2020hodge} informs the boundary conditions of galaxy evolution. By definition, SMGs are detected via their bright emission in the submillimeter \citep[e.g.][]{1997smail,1998hughes,2005chapman,2012oliver,2019simpson}, reflecting intense star formation activity (100s-1000s\,\Msunyr) reprocessed by massive dust reservoirs ($\gtrsim10^{8}\,$\Msun). Though degeneracies in star formation history (SFH) and attenuation can lead to large uncertainties in stellar mass, most multiwavelength follow-up studies agree that SMGs are among the most massive galaxies at their epochs \citep[$\sim10^{11}$\,\Msun\ at $z\sim2$;][]{2005borys,2011hainline,2012michalowski,2014michalowski,2024gillman,2025mckinney,2026junoli}, positioning them as major sites of baryonic assembly. 

Despite being among the most intrinsically luminous sources in the Universe, detailed stellar properties and assembly histories of SMGs are historically challenging to interpret due to their extreme dust obscuration. Given this high attenuation, their stellar components only become reliably accessible in the rest-frame near-infrared \citep{2026casey}, as rest-UV emission observed with e.g. \textit{HST} is heavily biased by dust obscuration. By pushing deeper and to longer near-infrared wavelengths, \textit{JWST} has proven its efficacy at detecting individual SMGs at high significance \citep[e.g.][]{2022chenb,2022cheng,2024gillman,2023mckinney,2023rujopakarn,2023wu,2023zavala,2024xiao,2025herard-demanche,2026mckinney}, revealing great structural diversity \citep[e.g. bars, spirals, bulges, trainwreck mergers;][]{2025mckinney,2025price,2026boogaardb}, suggesting a variety of formation pathways. \textit{JWST} spectroscopy also enables detailed line diagnostics and robust continuum detections, confirming chemical maturity \citep[e.g.][]{2026gillman,2026kiyota}, common AGN signatures \citep[e.g.][]{2026mckinney,2026kiyota}, and new evidence for heterogeneous star formation histories that remained inaccessible with photometry alone \citep{2025cooper}. While SMGs were historically interpreted as extreme outliers, analyses from the past decade generally find the canonical SMG to sit comfortably at the high-mass end of the star-forming main sequence \citep{2017michalowski,2020dudz} and the mass-metallicity relation \citep[][c.f. \citealt{2026gillman}]{2026kiyota}, representing a normal mode of massive galaxy evolution.

Galaxy morphology and spatially resolved stellar mass and star formation can provide additional evidence of a galaxy's formation pathway, broadly categorized as mergers or secular processes. Both mechanisms are known to generate SMGs \citep[e.g.][]{2024gillman,2025chan}, though kinematic analyses suggest the majority of SMGs are rotationally-supported disks \citep{2012hodge,2020rizzo,2021lelli,2023roman-oliveira} rather than the obvious trainwreck mergers common for local IR-luminous galaxies \citep{1996sanders}. Resolved spectral energy distribution (SED) analyses of SMGs are only recently possible with \textit{JWST}: most find wavelength-dependent morphologies driven by obscuration with dense, star-forming cores \citep{2026junoli}, some of which sit within quiescent disks \citep{2024lebail}, though a subset of systems are shown to host more extended star formation \citep{2023kamieneski,2024crespogomez,2026hamed}. Extended disks with a significant mass fraction in the outskirts likely grow through smooth accretion, as major mergers tend to destroy the disk, with the exception of axisymmetric mergers that instead generate collisional rings \citep{1996buta,2006elmegreen}. If the disk survives the merger, it is likely that most of the galaxy's stellar mass and star formation would still be funneled inwards to the core \citep{2006robertson,2008hopkins}. Whether a galaxy is fueled by secular processes or mergers, structural change is expected to occur alongside its eventual decline in star formation. In this framework, SMGs are expected to experience quenching and morphological transformations as the proposed progenitors of compact massive quiescent galaxies observed slightly later on \citep{2014toft}.

Understanding the structures and assembly pathways of SMGs at $z\geq4$ is particularly critical, as cosmic time itself places limits on massive halo assembly, rapid starburst and quenching mechanisms, and early dust production. There is a growing number SMGs at $z>4$ that have been studied in detail \citep[e.g.][]{2009daddi,2012hodge,2015hodge,2018tadaki,2018zavala,2018marrone,2019casey,2023hygate,2023mckinney,2026mckinney}, with GN20 at $z=4.055$ being perhaps the most well-studied to-date \citep{2005pope,2009daddi}. Through multiwavelength, spatially resolved spectrophotometric modeling, GN20 is found to host a gas-rich disk \citep{2010carilli,2012hodge,2024ubler,2026boogaarda} with clumps of younger star formation throughout the disk and arms \citep{2024crespogomez,2024bik}, and a distinct stellar and gas bar \citep{2026boogaardb} that feeds a dense, massive core. While it hosts a starburst extended over a radius of 4\,kpc \citep{2023colina}, it is proposed to be in the early stages of compaction and quenching \citep{2026hamed}. Recently, \citet{2026baker} reported a similarly extended, bright SMG at $z\sim4$, which they dub `Leviathan'. The authors present analysis of its \textit{JWST} spectra and multiwavelength photometry, finding it to be massive for its epoch and $\sim3\times$ more optically-extended than quiescent galaxies at matched stellar mass. Given their high stellar masses, high baryonic conversion efficiencies, and extended structures, GN20 and `Leviathan' represent unique laboratories to study the physical mechanisms driving bright, high-$z$ SMG assembly and quenching.

Here, we present a comprehensive modeling of RUBIES-166691 (also known as `Leviathan'), an ultra IR-luminous, extended galactic ring candidate at $z_{\rm spec} = 4.0497$. In this paper, we conduct spatially resolved spectrophotometric modeling, kinematic analysis, and an examination of the source's assembly pathway. We describe the observations in \textsection 2, the multi-wavelength physical characterization in \textsection 3, and the implications of this source within broader galaxy evolution paradigms in \textsection 4. Lastly, \textsection 5 summarizes. We assume a Chabrier IMF \citep{2003chabrier} and \textit{Planck} cosmology throughout this paper, adopting $H_0 = 67.7 \rm{\,km\,s^{-1}\,Mpc^{-1}}$ and $\Omega_{\lambda} = 0.6911$ \citep{planck}.

\section{Observations}

\subsection{Parent sample selection: submillimeter-detected galaxies with JWST spectra}

\begin{figure*}
    \centering
    \includegraphics[width=1\linewidth]{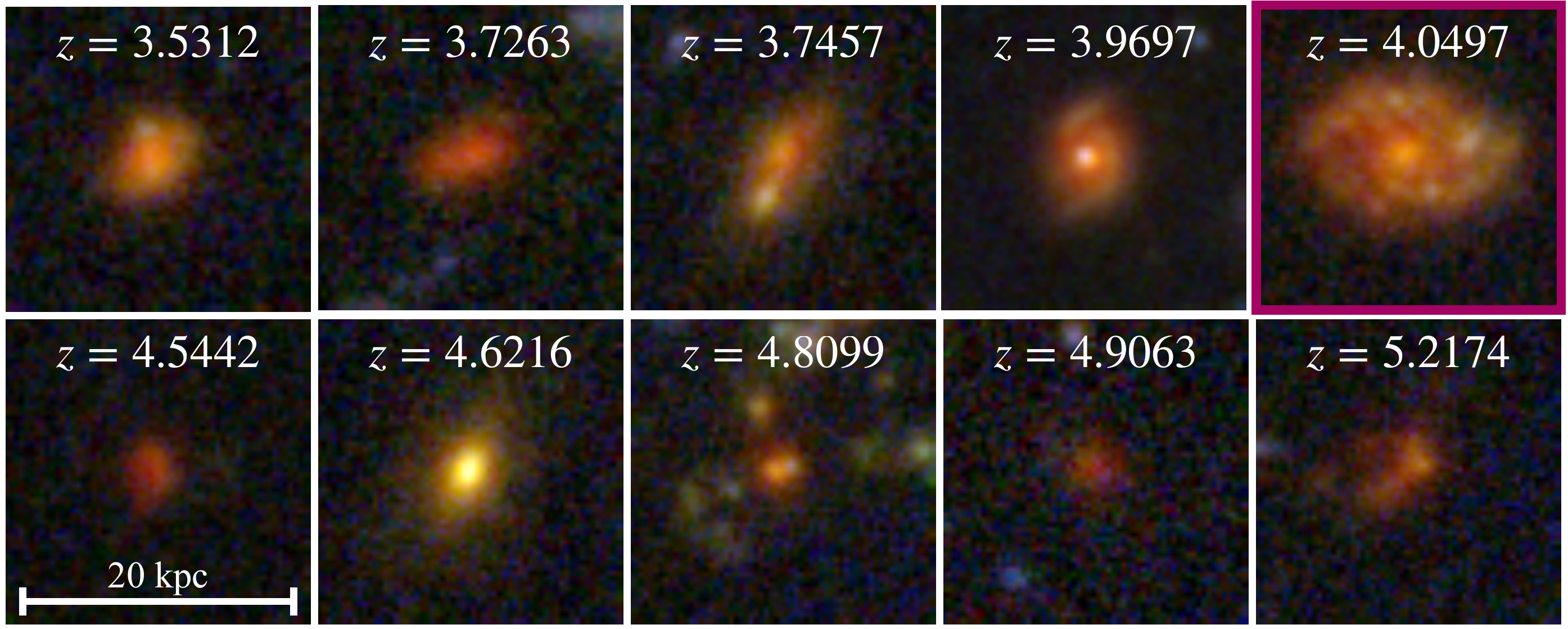}
    \caption{\textit{JWST} RGB images for all $z>3.5$ SMGs with secure spectroscopic redshifts from public NIRSpec/PRISM spectra to-date. Each cutout is $20\times20$\,kpc, with B = F150W, G = F277W, and R = F444W. The sources are all standard SMGs, ranging $S_{870\rm{\mu} m} = 1-6$\,mJy. While the bulk of the sample appear compact and fairly featureless, RUBIES-166691 (pink border) stands out, as it is extended over nearly $20$\,kpc and has a well-defined structure.}
    \label{fig:gallery}
\end{figure*}

RUBIES-166691 was drawn from a parent sample of submillimeter-detected galaxies in the \textit{JWST} deep fields. This parent sample was constructed via a search for all ALMA-detected galaxies that have public \textit{JWST} NIRSpec/PRISM spectra to-date in non-lensed deep fields. Specifically, we require a grade $\geq3$ redshift in the DAWN \textit{JWST} Archive \citep[DJA;][]{2025heintz} and a $>3\sigma$ ALMA Band 6/7 continuum detection. Note that this archival search does not require targets to be $>1\,$mJy in the submillimeter (as SMG are typically defined), and the parent sample includes some sub-mJy sources. In practice, all targets are IR luminous ($\gtrsim10^{12}$\,\Lsun), broadly in line with the traditional SMG category. This criteria results in a parent sample of $>100$ galaxies over $z\sim1-6$ in UDS, COSMOS, and GOODS-S. The comprehensive analysis of this larger sample will be presented in a future work (Cooper et al. in prep). Here, we analyze RUBIES-166691 (R.A. 02:17:27.3, Decl. -05:06:42.9), a known SMG at $z=4.0497$ and the most optically extended $z>3$ SMG in the parent catalog (Figure \ref{fig:gallery}). In this paper, we conduct joint ALMA + \textit{JWST} spectrophotometric analysis for the target, as it is notably unique among SMGs at this epoch given its size and structure.

\subsection{\textit{JWST}/NIRSpec data}

\textit{JWST} spectroscopic data for our target was obtained by Red Unknowns: Bright Infrared Extragalactic Survey \citep[RUBIES; GO\#4233, PI: A. de Graaff and G. Brammer,][]{2024degraaff}, a \textit{JWST} Cycle 2 program using the NIRSpec microshutter array (MSA) targeting bright, red, distant galaxies in the Cosmic Assembly Near-infrared Deep Extragalactic Legacy Survey \citep[CANDELS;][]{candels} regions. Priority 1 (and 2) targets for RUBIES are selected by \textit{JWST}/NIRCam colors, wherein F150W$-$F444W $>3(2)$ and F444W $< 27$ \citep[for more details on the RUBIES selection and sample, see][]{2024degraaff}. The NIRSpec spectrum was taken on 2024 December 19. MSA pointings were observed for 48 minutes each in the PRISM/CLEAR and the G395M/F290LP spectroscopic modes, with a standard 3-shutter slitlet and 3-point nodding pattern. 

The spectra were reduced and extracted with version 3 of \texttt{msaexp} \citep{2023brammerb}. Uncalibrated NIRSpec exposures are processed through the Stage 1 steps of the \textit{JWST} calibration pipeline, inserting an improved mask for ``snowball'' artifacts using \texttt{snowblind} \citep{2024davies} and applying a $1/f$ correction. Then, individual slits are identified and the 2D unrectified data are flat fielded. Background subtraction differs between the PRISM and G395M dispersers. For PRISM spectra, a master background model for the mask was constructed from the sky spectra extracted in empty shutters MSA shutters, which is then subtracted from the source spectrum. Given that the source is bright and extended across the slit, we detect three traces in the 2D PRISM spectrum, corresponding to the central core of the galaxy, and two bright clumps to the north and southwest (see Figure \ref{fig:cutouts}). The 1D spectra are extracted using a 6-pixel boxcar centered on each of the three traces in the rectified 2D spectra. 

For background subtraction in the medium resolution grating, the background is subtracted by taking image differences of the 2D flux-calibrated spectra cut out from the exposures taken at three offset positions within the standard nod sequence. Because this source is extended across the three-shutter slitlet, the DJA G395M spectrum is affected by self-subtraction when using the default nodded image difference background subtraction, and no emission lines are visible. We re-reduce the G395M spectrum using \texttt{msaexp} with a custom background model constructed from the extracted spectrum of the empty S200A1 fixed slit.

Target selection for the G395M masks in the RUBIES survey was agnostic of spectral collision on the detector from open shutters along the direction of dispersion. The 2D spectrum of our source shows contamination at $\lesssim3.65\ \mu$m from the sky background at $\sim\!5.1-5.4\ \mu$m of a slit spectrum of a slitlet open blueward of the source (RUBIES-174064). To account for the excess background contamination, we subtract out splines fit along the direction of dispersion in each row. The contaminant is broad and fairly flat across the blue end of the spectrum where we detect emission lines (\Ha\ and the \Nii\ doublet), so it is unlikely to affect the relative line ratios or centroids. However, the correction may affect total fluxes; given this, we limit our analysis of the G395M spectra to emission line ratios and apply these to the blended line in the PRISM spectrum in order to derive fluxes for the line complex (see \textsection3.1).

\subsection{Optical to near-infrared photometry}

\begin{figure*}
    \centering
    \includegraphics[width=1.\linewidth]{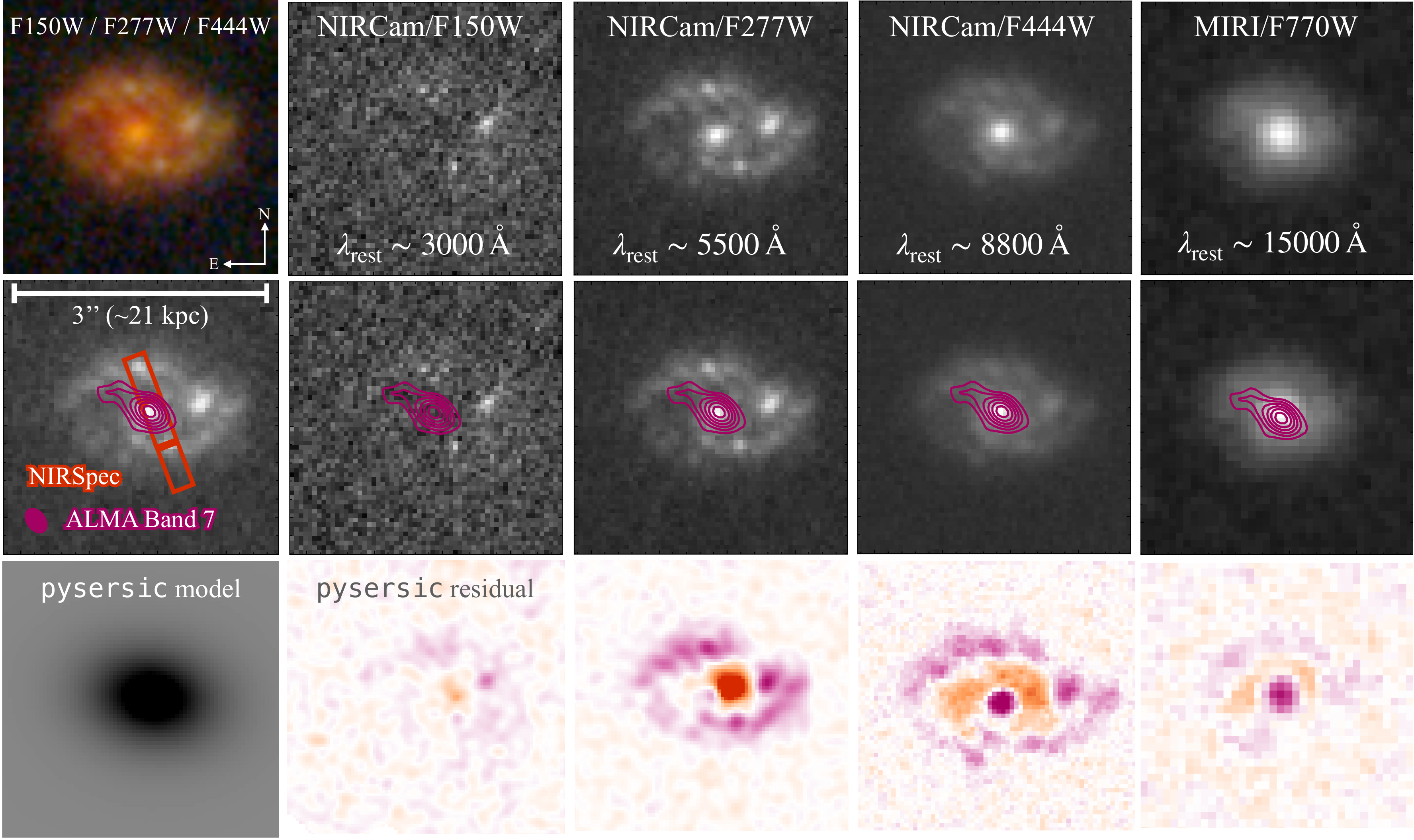}
    \caption{\textit{JWST} image cutouts and profile fits for the source, all $3^{\prime\prime}\times3^{\prime\prime}$. \textit{Top row:} From left to right, the \textit{JWST} RGB image (where B = F150W, G = F277W, and R = F444W), and individual F150W, F277W, F444W, and F770W images with effective rest-frame wavelengths labeled. The source is extended in each of these bands, over nearly $20$\,kpc. \textit{Middle row:} The same cutouts, with ALMA Band 7 contours in dark pink drawn at $3-8\sigma$ in $1\sigma$ increments. The leftmost cutout shows the relative positions of the NIRSpec slit (dark orange) and the ALMA continuum (dark pink contours), as well as the ALMA beam size (dark pink ellipse), overlaid on the F277W image. The NIRSpec slit and ALMA peak are coincident with each other and with the core of the galaxy. The extent of the slit also captures blue clumps in the north and southwest regions of the galaxy. \textit{Bottom row:} Profile fitting results from \texttt{pysersic}. The leftmost cutout shows the best-fit Sérsic model to F444W. The next three are the Sérsic model residuals in each band (F150W, F277W, F444W, and F770W), where pink is positive residuals (undersubtracted) and orange is negative residuals (oversubtracted). The residuals shown are (data$-$model), ranging [-0.25,0.25] for F150W, [-0.3,0.3] for F277W, [-0.5,0.5] for F444W, and [-5,5] for F770W for clarity. In each band, there is a clear outer and inner ring structure that is not well fit by a single Sérsic, as well as a significant compact core.}
    \label{fig:cutouts}
\end{figure*}

The source has public \textit{JWST}/NIRCam imaging from the PRIMER \citep{primer} and MINERVA \citep{minerva} surveys and other overlapping public \textit{JWST/HST} imaging. Together these programs obtained NIRCam imaging in F090W, F115W, F140M, F150W, F162M, F182M, F200W, F210M, F250M, F277W, F300M, F356W, F360M, F410M, F444W and F460M and MIRI imaging in F770W, F1280W, F1500W, and F1800W. A selection of image cutouts of the source are shown in Figure \ref{fig:cutouts}. The target falls just outside the footprint of archival Hubble Space Telescope (\textit{HST}) imaging from the CANDELS survey \citep[][]{2011grogin,2011koekemoer}. However, we note that the shortest wavelength detection ($>5\sigma$) for the source is F150W, therefore the galaxy would likely be non-detected or faint even in deep \textit{HST} imaging.

This work utilizes internal versions of the MINERVA UDS imaging and photometric catalogs, which will be available on the MINERVA website\footnote{\url{https://minerva.colorado.edu/}} and may be obtained from the MAST archive at \dataset[doi:10.17909/cg7r-tq15]{https://doi.org/10.17909/cg7r-tq15}. Full details regarding imaging reduction and mosaics will be provided in L. Robbins et al. (in prep.). Briefly, the imaging data reduction pipeline begins with the STScI-produced \texttt{rate} files, which are derived with the STScI \textsc{Detector1Pipeline} (\texttt{calwebb\textunderscore detector1}) routine. The \texttt{grizli} python package \citep{grizli} is used for flat-fielding, astrometric alignment to previously-observed \textit{JWST}/NIRCam F444W public imaging, chip-level background estimation/subtraction, cosmic-ray rejection, and drizzling to a common pixel scale of {0}\farcs{04}$~{\rm pixel}^{-1}$ based on the \texttt{JWST\_1293.pmap} STScI Calibration Reference Data System context. An additional background subtraction step on the drizzled mosaics is then performed using the \textsc{Photutils} \citep{photutils} \texttt{Background2D} function, with all objects masked before the background level is estimated. 

Photometric catalogs are constructed using an updated version of \textsc{Aperpy}\footnote{\textsc{Aperpy-2}: \url{https://github.com/astrowhit/aperpy/tree/aperpy-2}}. Catalog construction is described briefly in \citet{2026cutler-robbins}, and the full description of the \textsc{Aperpy-2} pipeline used for the MINERVA catalogs will be detailed in S. E. Cutler et al. (in prep.). In the updated routine, sources are detected using a \texttt{CHI-MEAN} detection scheme \citep[e.g.,][]{2001evans,2018drlica-wagner}. Catalog photometry is measured on images convolved to the resolution of the F444W point spread function (PSF). PSFs for each band are constructed using stacks of unsaturated stars and homogenized to the F444W resolution with \textsc{PyPHER} \citep{2016boucaud,2016boucaud_sw}. The fiducial MINERVA photometric catalogs adopt a ``super'' aperture prescription \citep{2003labbe}, where aperture photometry is measured in varying aperture sizes matched to the isophotal area of the source before scaling to a total photometry via the Kron radius \citep{1980kron} and PSF curve of growth.

\subsection{Far-infrared photometry}

The source was originally discovered as a single-dish submillimeter source by AzTEC \citep[AzUDS57;][]{2012michalowski} and SCUBA-2 \citep[UDS.0036;][]{2017geach}, and was resolved with multi-band ALMA follow-up in Band 7 \citep[UDS.0036; PIDs 2015.1.01528.S \& 2016.1.00434.S;][]{2019stach}, Band 6 \citep[ASXDF1100.006.1; 2013.1.00781.S \& 2015.1.00442.S;][]{2017ikarashi}, and Band 4 \citep[PIDs 2021.1.00705.S \& 2023.1.01520.S;][]{2022cooper}. We adopt the Band 7 flux density reported by \citet{2019stach}, and the Band 6 flux density from \citet{2017ikarashi}. The Band 4 flux density is derived from the unresolved, primary-beam corrected continuum image of the source (PID: 2021.1.00705.S) using \texttt{pyBDSF} \citep{2015mohan}. The submillimeter emission is shown against the \textit{JWST} cutouts in Figure \ref{fig:cutouts}; generally the dust and stellar emission are co-spatial, which we discuss further in Section \textsection3.3.

To constrain the dust peak of the far-infrared spectral energy distribution (FIR SED), we include Herschel/Spectral and Photometric Imaging Receiver (SPIRE) data at 250\um{}, 350\um{}, and  500\um{} from the Herschel Multi-tiered Extragalactic Survey \citep[HerMES; ][]{2012oliver}. The source is non-detected in Herschel/Photoconductor Array Camera and Spectrometer (PACS) 100\um{} and 160\um{} imaging and in Spitzer/Multiband Imaging Photometer (MIPS) 24\um{} imaging. The SPIRE photometry is blended with a nearby SMG at $z=3.0719$ (Cooper et al. in prep) approximately 30'' away, which is within the SPIRE beam, particularly at 350\um{} and 500\um{}. We adopt positional priors from the sources' ALMA detections, and deblend the SPIRE flux densities by fitting point-source models fixed to the positions of each ALMA source, using the SPIRE PSF from \cite{2013makiwa}. Given that the data are confusion limited, we conservatively adopt the confusion error from \citet{spire} as our uncertainties on these flux densities.

\subsection{X-ray \& Radio data}

The source is not detected in X-ray or radio. We check for an X-ray detection for the source within the deep \textit{Chandra} map of the UDS field obtained by the X-UDS survey, with a 1$''$ tolerance \citep{2018kocevski}. The source falls within the $0.33$\,deg$^2$ \textit{Chandra} footprint, and is not detected based on the catalog of X-ray point sources, which has a detection threshold of $4.4\times10^{-16}$\,erg\,s$^{-1}$\,cm$^{-2}$ in the full band ($0.5-10$\,keV). Radio flux densities within AS2UDS \citep[][]{2020dudz} are derived from 1.4\,GHz imaging taken with the Very Large Array (VLA), and have an average depth of $10$\,$\mu$Jy beam$^{-1}$. The source is not detected above $4\sigma$ in this VLA data.

\section{Analysis \& Results}

\subsection{Spectroscopic analysis}

The PRISM spectrum (Figure \ref{fig:sed}) shows bright red continua and two detected emission lines: blended \Ha+\Nii\ and \Sii. Given that the source is extended across the NIRSpec slit, we detect three distinct, spatially resolved components across the 2D spectrum. In the PRISM spectrum, the central core of the galaxy has a significant continuum detection, the upper and lower components have fainter continua, and each component has a significant detection of \Ha+\Nii. Line fluxes and associated uncertainties are measured based on a best-fit Gaussian to the emission lines (see Table \ref{tab:spec}). 

The higher resolution G395M spectrum resolves the \Ha+\Nii\ complex into individual lines (Figure \ref{fig:sed}). From Gaussian fits to these lines we derive a spectroscopic redshift of $z=4.0497\pm0.0003$. Emission is also spatially resolved in the G395M spectrum; we use this to deblend the \Ha+\Nii\ complex for each of the three components. The central component has an \Nii/\Ha\ ratio of $\sim1.2$, possibly consistent with some contribution from AGN, though non-detections in X-ray and radio rule out significant AGN emission \citep[see also Appendix H of][]{2026baker}. The north component has a \Nii/\Ha\ ratio of $\sim0.9$; the off-center location of the clump suggests this elevated ratio may be caused by shocks rather than AGN. Lastly, the southwest component is more consistent with a metal-rich starburst given its \Nii/\Ha\ $\sim0.6$. 

The spatially and spectrally resolved \Ha+\Nii\ complex in the G395M also enables some kinematic information to be extracted. By fitting each components' \Ha\ centroid with a Gaussian, we find that the north clump is offset from the central core by $v=-230\pm30$\,km\,s$^{-1}$ (blueshifted), and the southwest clump is consistent with the systemic velocity given the dispersion limit of the $R\sim1000$ spectrograph. This tentative kinematic offset is shown in the lower right subpanel of Figure \ref{fig:sed}.

In order to measure an \Ha\ SFR, it is necessary to correct for nebular dust attenuation, and in some cases, Balmer absorption. While the non-detection of \Hb\ (or any other Balmer or Paschen lines) limits our ability to robustly measure nebular attenuation, the ratio of \Ha\ and the \Hb\ upper limit provide some constraint of $A_V$. To estimate $A_V$ for each component, we take the ratio of the \Ha\ line flux and \Hb\ limit for each 1D spectrum. We then assume a dust attenuation law consistent with high-$z$ starbursts derived from the MOSDEF survey \citep{2020reddy}, shown to be generally consistent with the dust attenuation law derived for SMGs at cosmic noon \citep{2025cooper}. As expected based on the severe attenuation of \Hb, we find each component to be quite dust-obscured ($A_V \gtrsim 2-3$; Table \ref{tab:spec}). To correct for Balmer absorption, we take the best-fit SED --- as described in \textsection3.2 --- to correct the observed PRISM data; we find an \Ha\ correction factor of $1.22\pm0.03$. Lastly, the low resolution of the PRISM spectra ($R\sim100$) blends \Ha\ and \Nii; we correct for the contribution of \Nii\ to the blended line based on the observed ratio of \Nii/\Ha\ in the G395M spectrum. Note that we do not use the G395M-based line fluxes directly due to background contamination from an open blueward slitlet, making the absolute flux calibration uncertain and low fidelity compared to the PRISM spectrum. 

Taking into account the $A_V$ limit, absorption correction factor, and each \Nii/\Ha\ ratio, we then compute \Ha\ SFRs using the empirical relations in \citet{2012kennicuttevans} and calibrators from \citet{2011hao,2011murphy}. We report the estimated dust-corrected SFRs with errors propagated from measured line flux uncertainties in Table \ref{tab:spec}. These three individual SFRs of a few $\sim10\rm{s}$\,\Msunyr\ are consistent with the spatially resolved SED-based SFRs estimated for the individual components (Section \textsection3.5). Note that these \Ha\ SFRs should be taken as lower limits given that the dust correction is based on $A_V$ lower limits, and some fraction of \Ha\ flux may be hidden behind optically thick dust.

\begin{deluxetable*}{cccccccc}[t]
\setlength{\tabcolsep}{0.1in}
\tablewidth{1.\textwidth}
\tabletypesize{\footnotesize}
\tablecaption{Spectroscopic Properties\label{tab:spec}} 
\tablehead{
\colhead{Component} & {R.A.} & {Dec.} & {$F_{\rm H\alpha+[NII]}$} & {\Ha\ fraction} & {$F_{\rm H\beta}$} & {$A_V$} & {SFR$_{\rm H\alpha}$}\\
	\colhead{}  & \colhead{J2000} & \colhead{J2000} & \colhead{$10^{-20}\rm{\,erg\,s^{-1}\,cm^{-2}}$} & \colhead{}  & \colhead{$10^{-20}\rm{\,erg\,s^{-1}\,cm^{-2}}$} & \colhead{ABmag} & \colhead{\Msunyr} \\
	\colhead{(1)}  & \colhead{(2)} & \colhead{(3)} & \colhead{(4)} & \colhead{(5)} & \colhead{(6)} & \colhead{(7)} & \colhead{(8)}} 
\startdata
Core & 34.36378 & -5.11191 & $880\pm40$ & $0.38\pm0.07$ & $<50$ & $>3.8$ & $70\pm20$ \\ 
Southwest  & 34.36372 & -5.11201 & $1020\pm80$ & $0.56\pm0.07$ & $<140$ & $>1.9$ & $30\pm10$ \\ 
North & 34.36381 & -5.11178 & $1290\pm130$ & $0.46\pm0.06$ & $<150$ & $>1.9$ & $30\pm 10$  \\ 
\enddata
\tablecomments{Columns: (1) Object ID, (2) Right ascension, (3) Declination, (4) observed H$\alpha+$\Nii\ emission line flux and uncertainty, (5) fractional contribution of \Ha\ to blended H$\alpha+$\Nii\ complex based on G395M emission line flux ratios, (6) observed H$\beta$ emission line flux upper limit, (7) attenuation $A_V$ lower limit estimated from the Balmer decrement limit, and (8) dust- and absorption-corrected star formation rate estimated from H$\alpha$\ emission line luminosity (corrected for H$\alpha+$\Nii\ fraction based on G395M observations), with uncertainties propagated from observed line flux uncertainties.}
\end{deluxetable*}

\subsection{Integrated spectrophotometric modeling}

\begin{figure*}
    \centering
    \includegraphics[width=1.\textwidth]{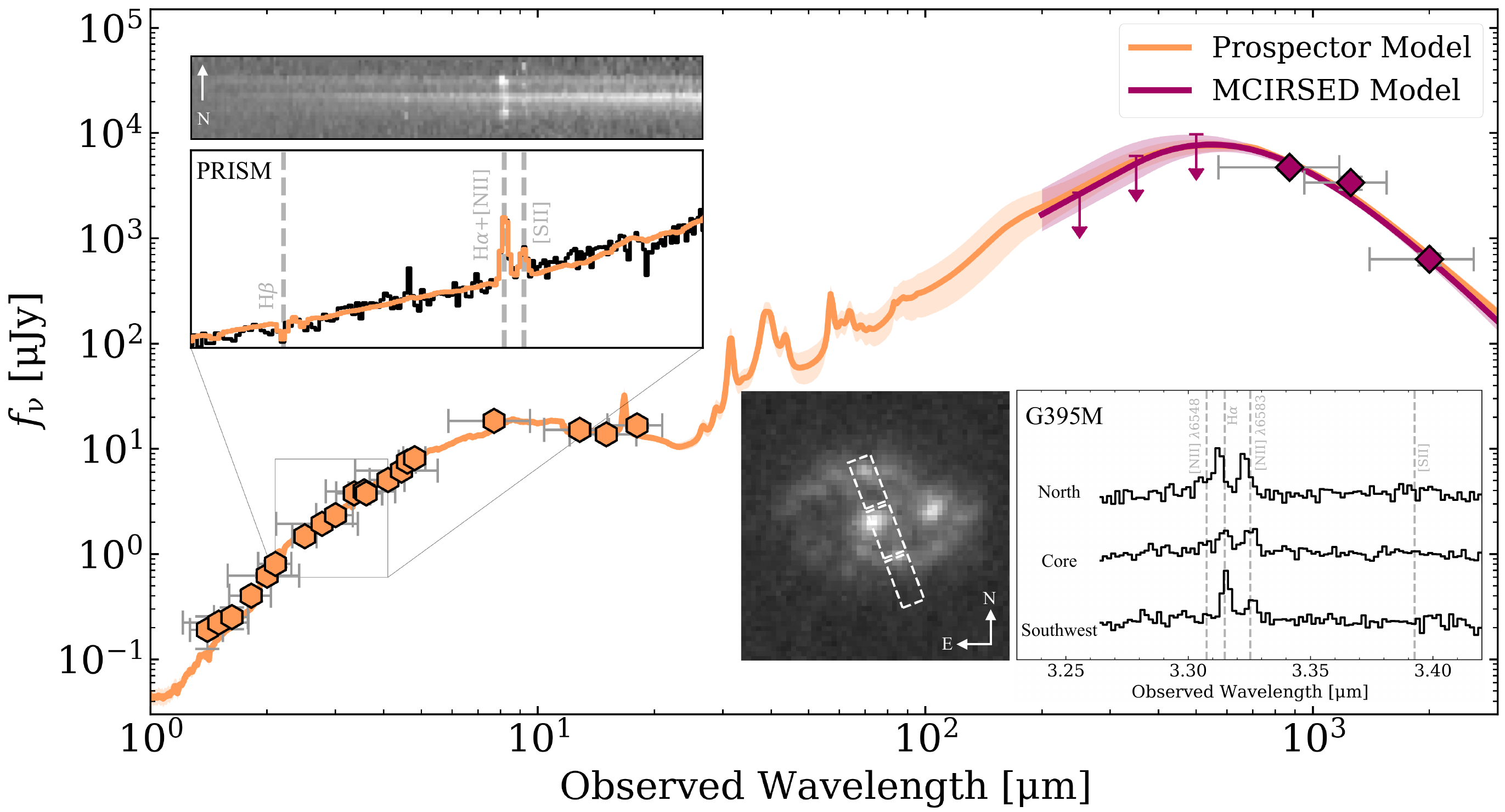}
    \caption{Spectra and integrated spectral energy distribution for RUBIES-166691. \textit{JWST} photometric data from NIRCam and MIRI are shown as orange hexagons, Herschel/SPIRE limits as pink arrows, and ALMA photometry as dark pink diamonds. The median best-fit \texttt{Prospector} model of the integrated spectrum and photometry is shown in orange, with the shaded region showing the interquartile range for the fit. The dark pink curve and shaded region shows the independent FIR SED model and uncertainties from \texttt{MCIRSED}. The PRISM 1D and 2D spectra are shown in the upper left inset, with redshifted emission lines marked in gray, and the \texttt{Prospector} fit of the integrated 1D spectrum in orange. The G395M 1D spectrum for each spatially resolved subregion is shown in the lower right inset, next to the F277W cutout and slit position for reference. Emission lines are marked in gray, at the redshift of the core.}
    \label{fig:sed}
\end{figure*}

We use the Bayesian SED modeling code \texttt{Prospector} \citep{Johnson2017, Johnson2021, Leja2017} with nested sampler \texttt{dynesty} \citep[][]{Speagle2020} to infer integrated global properties of RUBIES-166691 using the combined archival FIR photometry and MINERVA NIRCam/MIRI photometric dataset and RUBIES NIRSpec PRISM spectroscopy (see Figure \ref{fig:sed}).

We construct stellar population synthesis models from the MILES stellar libraries \citep[][]{Sanchez-Blazquez2006, Falcn-Barroso2011} and MIST isochrones \citep[][]{Choi2016, Dotter2016} in FSPS \citep[][]{fsps2009,fsps2010a,fsps2010b}. Redshift is allowed to slightly vary $z_\mathrm{fit}\in[4.0,4.1]$ and we fit with a wide prior on total formed stellar mass $\log (M_{*,\mathrm{formed}}/\mathrm{M_\odot})\in[7,12]$ and metallicity $\log(Z/\mathrm{Z_\odot})\in[-1,0.19]$ (all with flat priors). We parametrize the SFH with a seven-bin ``continuity'' SFH \citep{Leja2019}, where the first three bins have widths 10, 40, 50 Myr, after which the remaining four are logarithmically spaced in lookback time. We assume a two-parameter \citet{Kriek2013} dust attenuation law ($\tau\in[0,4]$, $\delta\in[-1,0.4])$ and fix the optical depth around young stars ($<10$ Myr) to be twice that of the rest of the stellar population. To preserve energy balance and fit the ALMA observations we include the \citet{2007draine} dust emission model with free parameters $q_\mathrm{PAH}\in[0.1,10]$, $U_\mathrm{min}\in[0.1,15]$, and $\gamma\in[0.0,0.15]$. We implement the nebular emission line marginalization module, in which the \Ha, \Hb, \Oiii, \Nii, and \Sii\ emission lines are fit with simple Gaussian profiles without ascribing their source to any physical process (i.e., star formation). 

In addition to the fiducial physical model choices described above, we experimented with other options. Modeling emission lines as resulting from star formation and fitting the ionization parameter $\log U\in[-4,1]$ results in properties consistent with those inferred when emission lines are marginalized. Letting the ratio of optical depth of dust around young stars relative to older stars vary as a free parameter also does not affect our results. Including a simple two-parameter AGN torus hot dust emission template \citep[][]{2008nenkova, Leja2019} infers negligible contribution from such emission ($f_\mathrm{AGN,MIR}\lesssim 2.5\%$) so we do not include this template in the fiducial model. Although the elevated \Nii/\Ha\ ratio in the core suggests possible AGN presence, any AGN contribution to the integrated light of the source is likely very minimal, supported by radio and X-ray non-detections.

The SPS models are then convolved with the JDOX resolution curve for the NIRSpec PRISM (multiplied by a factor of 1.3; \citealt{Slob2024, DeGraaff2023, Nanayakkara2024}). We flux-calibrate the observed PRISM spectrum using the \texttt{PolySpecModel} procedure, scaling the spectrum to the model with a two-degree Chebyshev polynomial at each likelihood call. The velocity dispersions of stars and gas are fit as two independent parameters, $\sigma_*\in[0,1000]\ \mathrm{km\ s^{-1}}$ and $\sigma_\mathrm{gas}\in[0,1000]\ \mathrm{km\ s^{-1}}$. To account for bad pixels and mismatch between the model and spectra we include a spectroscopic outlier model where the uncertainties of a fraction of spectroscopic outlier data points $f_\mathrm{out}\in[10^{-5}, 0.2]$ are inflated by a factor of five. A noise jitter term $j_\mathrm{spec} \in[0.5,3.0]$, multiplied to all spectroscopic uncertainties, is also included in the fit to account for systematically underestimated NIRSpec uncertainties \citep{2023maseda}.

Based on this best-fit integrated SED, we derive a high stellar mass of $M_{\star} = 11.4\pm0.1$\ log$_{10}$\Msun, SFR$_{\rm 100} =$ $ 270^{+70}_{-60}$\,\Msunyr, and stellar dust attenuation $A_{V} = 1.9\pm0.1$. \citet{2026baker} also use \texttt{Prospector} to fit the integrated, multi-band \textit{JWST} photometry, and find a consistent stellar mass, SFR, and attenution within uncertainties. Though our model is generally well-fit to the observed photometry, we find that the integrated model prefers a solution that slightly underestimates the rest-UV. We attempt to address this underfitting via spatially resolved SED fitting in \textsection3.5.

\subsection{Independent FIR SED modeling}

To mitigate concerns with energy balance assumptions due to complex star-dust geometry, we also fit the FIR SED independently to verify the derived FIR properties. Each galaxy's FIR SED is fit to a modified blackbody added piecewise with a mid-infrared power law fit using Bayesian analysis tool \texttt{MCIRSED} \citep{2022drew}; best-fit SEDs are derived based on a Markov chain Monte Carlo (MCMC) convergence. The mid-infrared power law is joined to the modified blackbody at the point where the blackbody slope is equal to the power law index $\alpha_{\rm MIR} = 2$ \citep[consistent with other works, e.g.][]{2010kovacs,2012casey,2012u}. The general opacity model is assumed, where the optical depth ($\tau$) equals unity at $\lambda_{\rm rest} = 200$\um{} \citep[e.g.][]{2011conley,2012greve}. Though some recent works have suggested $\lambda_{\rm rest} \lesssim 100$\um{} \citep[e.g.][]{2017simpson,2023smail,2024liao,2024ward}, we note that the exact adopted value of the opacity transition has little impact on the modeled SED, and is not expected to affect our FIR SED fitting results.

Input into the FIR SED fitting routine is the spectroscopic redshift and the FIR/mm photometry from \textit{Herschel}/SPIRE and ALMA (at 250\um{}, 350\um{}, 500\um{}, 870\um{}, 1250\um{}, and 2000\um{}) with associated uncertainties for the flux density measurements. Our fixed parameters are $\alpha_{\rm MIR} = 2$ and $\lambda_0 = 200$\um{} (the wavelength where optical depth equals unity, near the intrinsic peak of the dust SED). We find the best-fit dust SED with measurements for each of the following free parameters: total IR luminosity ($L_{\rm IR}$, taken from 8 to 1000 \um), dust emissivity index ($\beta$; the Rayleigh-Jeans slope), dust temperature ($T_{\rm dust}$), and rest-frame peak wavelength ($\lambda_{\rm peak}$). The last two variables have a fixed relationship given our assumed opacity model with $\lambda_0 = 200$\,\um{} (see Figure 20 of \citealt*[][]{dsfgcaseyreview}). We then convert our $L_{\rm IR}$ measurements to a SFR$_{\rm IR}$ using the total IR calibrator from \citet{2011hao} and \citet{2011murphy}, as summarized in the \citet{2012kennicuttevans} review. Based on this FIR SED fitting routine, we derive total IR luminosity $L_{\rm{IR}} = 12.54_{-0.12}^{+0.17}$\ log$_{10}$\Lsun, SFR$_{\rm IR} =$ $ 520^{+250}_{-120}$\,\Msunyr, dust temperature $T_{\rm dust} = 35\pm16$\,K, and depletion time $\tau = 490^{+250}_{-130}$\,Myr. The FIR SED fit is shown in Figure \ref{fig:sed}. The derived $L_{\rm{IR}}$ and $T_{\rm dust}$ for the source are consistent within uncertainties with the quantities derived in AS2UDS \citep{2020dudz} and in \citet{2026baker}.

The correlation with $S_{2mm}$ and $M_{\rm dust}$ has been well established, wherein the 2\,mm flux density traces cold dust mass \citep[e.g.][]{2014scoville,2018liang,2020dudz}. To derive a dust mass for the galaxy, we assume the optically thin, isotropic case wherein dust emission emerges as a simple, single-temperature modified blackbody ($B_\nu$), following the procedure in \citet{2019casey}. We adopt a single mass-weighted dust temperature of 25\,K \citep[consistent with][]{2016scoville,2019casey}, given that the vast majority of a galaxy's dust mass radiates at cold temperatures, though hot dust can contribute substantially to a galaxy’s IR luminosity (reflected in measurements of the dust temperature from SED fitting, which are instead luminosity-weighted). We adopt a mass absorption coefficient of dust from \citet{2001li} at the rest-frame frequency ($\kappa_\nu = 1.49$\,cm$^2$\,g$^{-1}$). We derive a dust mass of $M_{\rm dust} =(2.9\pm0.4) \times 10^9$\,\Msun, consistent with independent modeling from \citet{2026baker}.

\subsection{Multi-wavelength morphological properties}

In Figure \ref{fig:cutouts}, we present multiwavelength cutouts of the galaxy, including a \textit{JWST} RGB image. Qualitatively, the source is extended in the rest-optical through rest-near-infrared, and notably is resolved in MIRI/F770W. In bluer rest-optical (i.e. NIRCam/F277W), the source shows a ring-like structure with three bright clumps (to the north, west, and southwest), a comparably bright central core, and a faint region to the east. This clumpy disk or ring-like morphology is also visible at redder rest-optical wavelengths (e.g. NIRCam/F444W). The light profile remains extended but appears more smooth in MIRI/F770W, though this is likely driven by the MIRI PSF rather than a physically distinct structure at longer wavelengths. Overall, the galaxy is optically-extended, with a complex disk or ring structure with relatively bluer clumps surrounding a redder core. The peak of the dust emission (traced by multi-band ALMA continuum imaging) is coincident with the central core, and slightly extended away from the bright blue clumps, along the region where the rest-optical emission is generally fainter.

To quantitatively model the light profile, we use \texttt{pysersic} \citep{pysersic} to fit a single Sérsic profile to the galaxy in the \textit{JWST} bands. At F444W, we find $R_{\rm e}^{F444W} = 4.37\pm 0.01$\,kpc, consistent with \citet{2026baker}. Given its complex morphology, significant residuals remain both in the compact core and across the entire outskirts, along the ring-like structure. We repeat this procedure in the MIRI bands with a single Sérsic prior, and find the galaxy to be at least marginally resolved (with a radius $>2$\,pixels) in F770W ($R_{\rm e}^{F770W} = 1.89\pm 0.03$\,kpc), F1280W ($R_{\rm e}^{F1280W} = 1.4\pm 0.2$\,kpc), and F1500W ($R_{\rm e}^{F1500W} = 1.3\pm 0.2$\,kpc). Notably, while the F770W image appears fairly smooth, the residuals of the single Sérsic fit reveal the same ring-like structure noted at rest-optical. At F444W, this disk or ring-like structure is approximately 15\,kpc across the extent of the galaxy at its widest point.

The dust size measured at Band 6 in the uv-plane is $R_{\rm e}^{\rm dust} = 2.2\pm0.2$\,kpc \citep{2017ikarashi}, on the upper end of typical $\sim1-2$\,kpc dust sizes for SMGs \citep{2015simpson,2015ikarashi,2016hodge,2017ikarashi,2019gullberg,2020tadaki}. Based on the F444W-derived stellar size, this results in a dust to stellar radius ratio of $0.5\pm0.1$, modestly consistent with literature values for SMGs of $\sim0.7$ \citep{2019gullberg,2022chen,2023smail}. Though optical and FIR emission in obscured galaxies can have spatial offsets of approximately {0}\farcs{2}$-${0}\farcs{6} \citep[e.g.,][]{2018franco,2018elbaz} due to e.g. differential dust-attenuation by a clumpy dust distribution across the galaxy \citep[][]{2005seibert,2009boquien}, here, we find that the ALMA peaks (in Band 4, 6, \& 7) and the \textit{JWST} continuum imaging are broadly coincident. 

\subsection{Spatially resolved SED fitting}

Given the large extent and complex structure of the galaxy, we set out to conduct spatially resolved SED fitting for the source. We adopt a spatially contiguous, color-based binning procedure to identify coherent, likely physically associated regions across the galaxy extent. First, we bin pixels together to ensure sufficient signal-to-noise for robust spatially-resolved SED fits. Instead of using Voronoi tessellation, which groups pixels purely by location and signal-to-noise ratio \citep[e.g.,][]{cappellari03,wuyts12}, we include information about the color of each pixel to ensure that regions with similar stellar populations are binned together. We define the galaxy's total footprint following a slightly dilated version of the MINERVA segmentation map, then log-stretch each NIRCam band and rescale the flux in each pixel to lie within the interval $[0,1]$. Each pixel is described by a vector of these normalized fluxes. We fit a Gaussian mixture model \citep{scikit-learn} with eight components to these per-pixel vectors; this assigns each pixel to one of eight distinct color classes. We segment each color class to ensure that every bin represents a single contiguous region of pixels with similar colors. For this galaxy, this procedure results in 32 spatial bins. We visually inspected the resulting bins to ensure that features such as the central bulge, inner ring, and outer ring clumps were recovered.

\begin{figure}[h]
    \centering
    \includegraphics[width=0.4\textwidth]{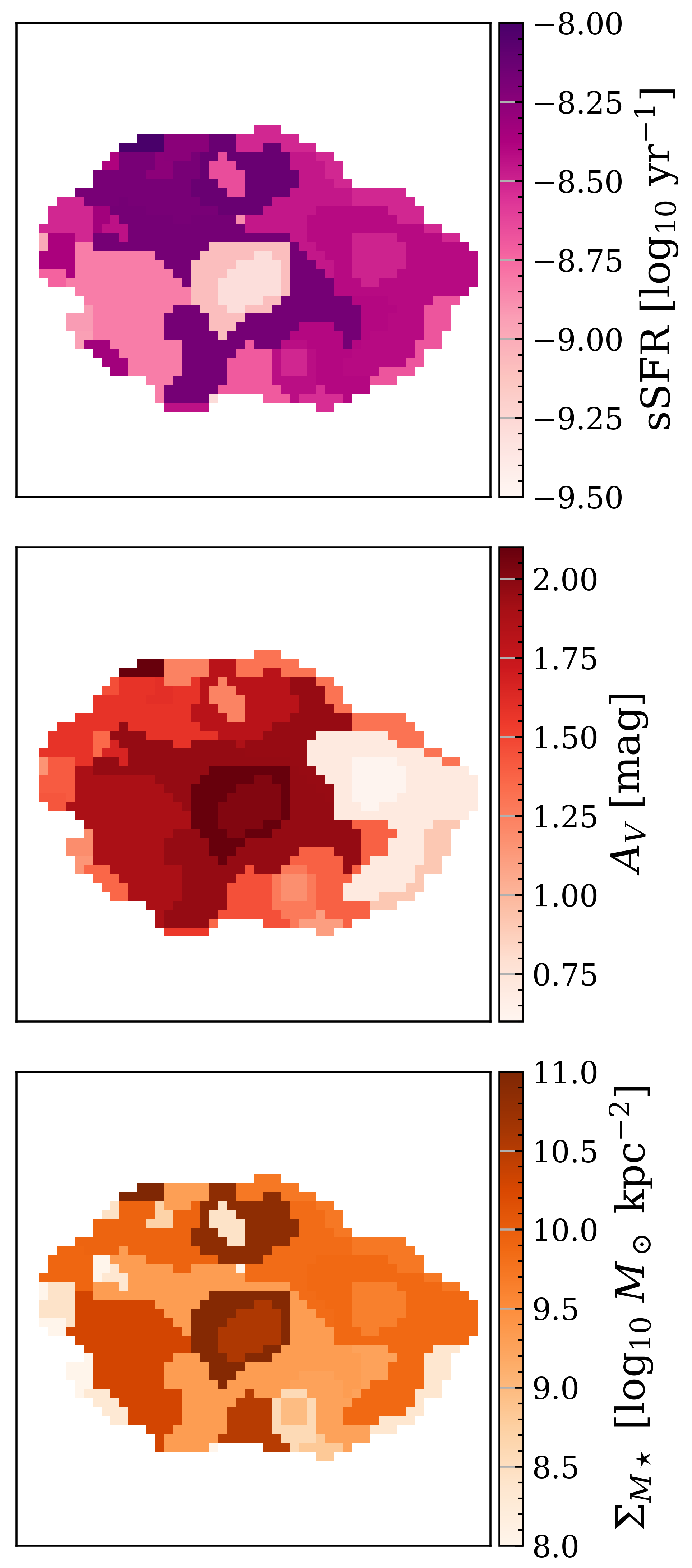}
    \caption{Spatially resolved properties derived from color-binned \texttt{Prospector} fits. From top to bottom, maps show specific star formation rate (sSFR), stellar attenuation ($A_V$), and stellar mass surface density ($\Sigma_{M\star}$). The core is obscured, hosts a higher density of stellar mass, and is surrounded by an inner ring of obscured star formation and an outer ring of relatively less obscured star formation.}
    \label{fig:resolved}
\end{figure}

After these color-based bins have been defined, we perform spatially resolved SED fitting with two procedures. First, the nonparametric SFH SED fitting code \texttt{Dense Basis} (\citealp{2017ApJ...838..127I}; \citealp{2019ApJ...879..116I}) is applied independently to each bin. We adopt a Chabrier IMF \citep{chabrierimf}, \citet{2000calzetti} dust attenuation law, and MILES + MIST isochrones and stellar tracks. CLOUDY photoionization models in Flexible Stellar Population Synthesis (FSPS) are adopted to model composite stellar and nebular emission (\citealp{2009conroy} \citealp{2010conroy}). The following priors and parameter choices are used: uniform priors on $\log ({M_{\star}/M_{\odot}})$ $\in$ [6,12], $\log (\mathrm{sSFR/yr^{-1}})$ $\in$ [-12,-7], $A_{V}$ $\in$ [0,6], $\log ({Z/Z_{\odot}})$ $\in$ [-2,0.5], $z$ $\in$ [4.04,4.07], and three-component Dirichlet SFH with $\alpha_{\mathrm{SFH}}$ = 10. The choice for $\alpha_{\mathrm{SFH}}$ = 10 was motivated by exploratory tests using different values of the concentration parameter ($\alpha_{\mathrm{SFH}}=3, 5,$ and $10$). These tests showed that the lower values produced M-shaped SFH reconstructions that prescribe a physically unlikely starburst at $z>>10$, whereas $\alpha_{\mathrm{SFH}}=10$ yielded more structured SFH shapes. We therefore adopt $\alpha_{\mathrm{SFH}}=10$ for our fiducial analysis. Note that the redshift is fixed at the spectroscopic value $z$ = 4.05 with an uncertainty of $\Delta z$ = 0.01 in \texttt{Dense Basis}. From the sum of the resolved fits, we find a high total stellar mass of $M_\star = 11.45^{+0.05}_{-0.03}$\ log$_{10}$\Msun, and a total SFR $60^{+30}_{-10}$\Msunyr, an order of magnitude lower than the total SFR inferred from the integrated \texttt{Prospector} and \texttt{MCIRSED} fits. This discrepancy is primarily driven by uncertainty in the SFH, as the resolved \texttt{Dense Basis} model prefers a post-starburst solution for all regions across the source. 

Next, we follow a similar procedure using SED fitting code \texttt{Prospector}. We adopt a non-parametric, logarithmically-spaced SFH, a mass function prior, a Gaussian mass-metallicity prior, and a non-parametric SFH prior following the \texttt{Prospector-$\alpha$} framework \citep{2017leja}. From the sum of the resolved \texttt{Prospector} fits, we find a lower stellar mass of $M_\star = 11.03^{+0.10}_{-0.09}$\ log$_{10}$\Msun, and a total SFR of $290^{+120}_{-70}$\Msunyr, broadly consistent with the integrated SFRs. Here, the resolved \texttt{Prospector} model allows for younger star formation in the clumps, and a slightly older, post-starburst solution for the central core region. 

We then use the stellar mass, dust attenuation, and SFR outputs returned by \texttt{Dense Basis} and \texttt{Prospector} to assign physical properties to the spatial bins for the two models. Note that the maps from \texttt{Dense Basis} and \texttt{Prospector} are qualitatively consistent, though their absolute values differ due to uncertainty in age/SFH. Though we cannot definitively rule out either model result, we slightly prefer the \texttt{Prospector} model given 1) tension between the observed IR luminosity and the post-starburst solution found by \texttt{Dense Basis}, 2) overall more obscured star formation found by \texttt{Prospector}, which is more in line with the IR luminosity, and 3) slightly lower $\chi^2$ values from the \texttt{Prospector} modeling. Figure \ref{fig:resolved} shows the specific star formation rate (sSFR), stellar attenuation ($A_V$), and stellar mass density ($\Sigma_{\star}$) maps derived from the \texttt{Prospector} outputs. The $\Sigma_{\star}$ map shows that the central bins (the core region) contain the highest stellar mass surface density and high obscuration. The attenuation map shows $A_V$ $\sim1.5-2$ extending in the similar eastward direction to the ALMA contours shown in Figure \ref{fig:cutouts}, with lower attenuation along the outer ring and blue clumps. Both the clumps and the inner dusty ring have relatively high sSFRs.

\section{Discussion}

In this work, we characterize one of the most optically-extended high-$z$ SMGs known using resolved spectrophotometric data spanning rest-UV to FIR. Here, we discuss possible formation mechanisms of the source, and its implications for massive galaxy evolution in the first few Gyr. 

\subsection{A high redshift galactic ring}

As seen in Figure \ref{fig:gallery}, RUBIES-166691 has a notable structure among SMGs at similar redshifts, which may indicate a unique assembly mechanism. Given this clear structure, we explore the physical processes that could generate its morphology, whether the structures are spiral arms or a galactic ring. Star-forming galactic rings \citep{1976lynds,1976theys,1977theys} can be formed by internal resonant processes from spiral arms or bars \citep{1996buta,2015Herrera-Endoqui,2015buta}, high-angular momentum cosmic web accretion \citep{2020dekel}, or nearly axisymmetric collisions \citep{1987appleton,1997struck}. Each leaves morphological, kinematic, and starburst signatures on the galaxy. While detailed kinematics are required to unambiguously distinguish these scenarios, here we explore the evidence supporting a merger versus secular/resonance process.

Collisional rings are formed from a specific interaction geometry: a nearly axisymmetric, high speed major merger between an existing disk and a partner galaxy. While most major mergers tend to funnel the galaxy's stellar mass and star formation inwards towards the core \citep{2006robertson,2008hopkins}, an axisymmetric interaction triggers radially expanding density waves, which compresses the gas and initiates starbursts on the outskirts along an expanding ring. During the collisional ring phase, these systems form a well-defined star-forming ring, and typically retain their nucleus. The resulting ring and clump structures are modeled and observed to exist only briefly, on the order of 100\,Myr \citep{2011conn,2012smith,2018renaud,2023martinezdelgado}, though the influence on star formation can begin $\sim50\,$Myr earlier than the collision \citep{2012scudder,2013patton,2016sparre,2018renaud,2026khoram}. Their specific interaction geometry makes collisional rings a relatively rare class of mergers, comprising only $\sim$0.01\% of local galaxies \citep{2009madore}. Given the increasing merger rate with redshift \citep[e.g.][]{2003conselice}, it is expected that collisional rings are more common at $z>2$, though their precise abundance remains contested.

To-date, only a handful of ring galaxy candidates have been characterized at high redshift \citep[e.g.][]{2020yuan,2025nestorshachar,2026perna,2026li,2026khoram,2026vizgan}. These galaxies vary in radii from $\sim2-10$\,kpc, with notable star-forming clumps akin to those visible in the outer ring of our source. The burst of star formation along an outer ring results in a negative radial stellar age gradient in the disk \citep[e.g.][]{2026chowmartinez}; spatially resolved modeling also demonstrates this negative age gradient for our source. 

Typically, collisional ring systems have a partner galaxy nearby with a mass $\gtrsim10\%$ of the primary galaxy mass \citep{2004lavery}. There is a nearby system spectroscopically confirmed at $z=4.054\pm0.001$ \citep[from PID: 5224;][]{2024MoM}, $\sim3''$ away from RUBIES-166691, corresponding to $\sim23$\,kpc in projection and $300\pm60$\,km s$^{-1}$ in velocity space. Though the mass ratio of $\sim1:24$ is below typical major merger thresholds, its proximity makes it a likely merger companion, possibly supporting the collisional ring case.

A galactic ring structure --- or alternatively, spiral arms --- can also be generated by internal resonance rather than requiring a major interaction. Indeed, the majority of local rings are formed by resonance phenomena rather than collisions \citep{1996buta}. In most cases, this internal resonance is driven by a rotating bar as it disturbs gas clouds in the disk, though spiral density waves can also create a ring structure. Bars at high redshifts are thought to be more prone to transience and dissolution: a larger central mass concentration \citep{2004shen,2005athanassoula}, gas accretion \citep{2002bournaud}, and mergers \citep{2021ghosh} can all contribute to bar weakening. Yet, the rarity of bars in the early Universe remains contested; \citet{2025guo} suggest bars are exceedingly rare at $z\sim4$, where our source sits, with a bar fraction of $<10\%$ at $z\sim2-4$. However, a few recent works find rapid bar formation in high-redshift, gas-rich sources \citep{2026boogaardb,2026blandhawthorn}. Simulations also predict a large population of smaller bars that are not detectable even with \textit{JWST} \citep{2022rosas-Guevara}. Typically resonant rings are formed alongside bar formation, though it is possible a weak or transient bar may have driven ring formation, yet is undetectable during the observed ring phase; this offers a potential resonance-origin for the ring, given the lack of a clear bar in RUBIES-166691.

To attempt to distinguish resonant processes from an interaction, we examine the dynamics of the system. In the case of spiral arms or a resonance-driven ring, we would expect to see ordered rotation and nearly symmetric kinematic offsets along the major axis. The southwest component is slightly offset from the minor axis, so in the case of ordered rotation, we expect some kinematic offset. We consider the case wherein the observations are rotation-dominated but low SNR. In the limiting case, we take the dynamical mass to be equal to the most conservative stellar mass estimate (log$_{10}$$M_\star = 11.03^{+0.10}_{-0.09}$\,\Msun; the true dynamical mass is likely much larger) and the effective radius ($R_{\rm e} = 4.37\pm0.01$; an underestimate of the galaxy extent). Given the angle of offset from the minor axis ($\alpha\sim37º$) and the inclination angle ($i\sim44º$, assuming a circular disk), we expect to observe rotation at $v\gtrsim180$\,km\,s$^{-1}$. While this is larger than the observed offset of $v\sim57$\,km\,s$^{-1}$, given that this limit is comparable to the dispersion limit of $160$\,km\,s$^{-1}$, we cannot confidently rule out ordered rotation based on this component. The north component is aligned with the minor axis, so in the case of ordered rotation, we do not expect to observe any kinematic offset. Yet the north component does have a marginally detected kinematic offset slightly greater than the dispersion limit ($v\sim230$\,km\,s$^{-1}$). This is in slight tension with ordered rotation, and is more consistent with disordered kinematics from a collision.

Assuming the system is a collisional ring, the timescale of the collision can be estimated via $T_{\rm impact} = r_{\rm ring}/v_{\rm exp}$, where $r_{\rm ring}$ is the radius of the ring and $v_{\rm exp}$ is the velocity of the uniformly expanding density wave. Adopting the kinematic offset of $v=230\pm30$\,km\,s$^{-1}$ to be the expansion velocity, the ring to have $r_{\rm ring}=8.5\pm1$\,kpc, and accounting for the dispersion limit of the spectrograph, we find $T_{\rm impact}=36\pm24$\,Myr. This is aligned with the estimated lookback time of the recent burst inferred from resolved SFHs (from \texttt{Prospector}) of the outer ring clumps (north, west, southwest) and the inner dusty region. This dynamical estimate is consistent with expectations for collisional ring expansion velocities \citep[from 10s-100s\,km s$^{-1}$;][]{2011conn,2015parker,2025pasha,2026khoram}, phase duration ($\sim100$\,Myr), and impact time \citep[few 10s\,Myr;][]{2026perna}. Still, we note that our kinematic evidence is limited by relatively low fidelity, low resolution spectra, and should be considered a very rough estimate.

Whether the candidate ring formed via interactions or internal resonance, we find that the outer blue ring hosts a large fraction of the system's total star formation, in contrast with expectations for typical SMGs. Based on the spatially resolved SED fits from \texttt{Prospector} (Figure \ref{fig:resolved}), RUBIES-166691 hosts $\sim46\%$ of its total star formation in the outer blue ring and clumps. The dusty inner ring hosts a comparable fraction as the outer blue ring, with $\sim44\%$ of the total star formation in the inner ring. This is consistent with analysis of similar high-$z$ ring candidates that find the bulk of recent star formation is in the ring \citep[e.g.][]{2020yuan}. While this modeled distribution of star formation is in tension with observations of typical SMGs --- wherein most of the star formation is concentrated in the core of the galaxy --- it remains possible that some contribution of centrally concentrated, highly obscured star formation may be undetected by NIRCam. Yet, in their NIRCam-based analysis of obscured star-forming galaxies, \citet{2024lebail} find that most of their obscured galaxy sample has a highly obscured, compact, star-forming core. They find the majority of the total SFR is hosted in the core, with a small fraction of its total stellar mass in the core; $\sim23$\% have a star-forming core embedded in a quiescent disk, interpreted as outside-in quenching. We find an opposite distribution of mass and star formation for RUBIES-166691. In contrast to the distribution of star formation, the central core hosts only $\sim8\%$ of the total star formation, while contributing $\sim35\%$ of the total stellar mass. Whether resonance-driven or collisional, if the source is a galactic ring, this could make it the highest redshift galactic ring observed to-date. 

RUBIES-166691's unique structure may indicate a different assembly mechanism --- either for the source individually, or for some subset of high-$z$ SMGs more broadly --- compared to canonical cosmic noon SMGs. Recent analyses of joint \textit{JWST} + ALMA morphologies of SMGs find that the brightest, high-redshift subset of SMGs may differ from the dominant cosmic noon SMG population, wherein around half of bright SMGs are merger-driven \citep{2025hodge}, with the merger fraction increasing with redshift \citep{2025ren}. This may provide additional support to the collisional ring case, though we note that RUBIES-166691 is unlikely to be classified as a merger based on traditional morphological criteria as it is largely disk-like and undisturbed (consistent with known collisional rings). Detailed kinematics for RUBIES-166691 and similar analyses for larger samples of $z\geq4$ SMGs will help determine whether the high-$z$ SMG assembly mechanism is physically distinct from cosmic noon SMG assembly, or if RUBIES-166691 is a unique case.

\subsection{Stellar mass assembly and pathway to quiescence}

\begin{figure*}[t]
    \centering
    \includegraphics[width=1.\textwidth]{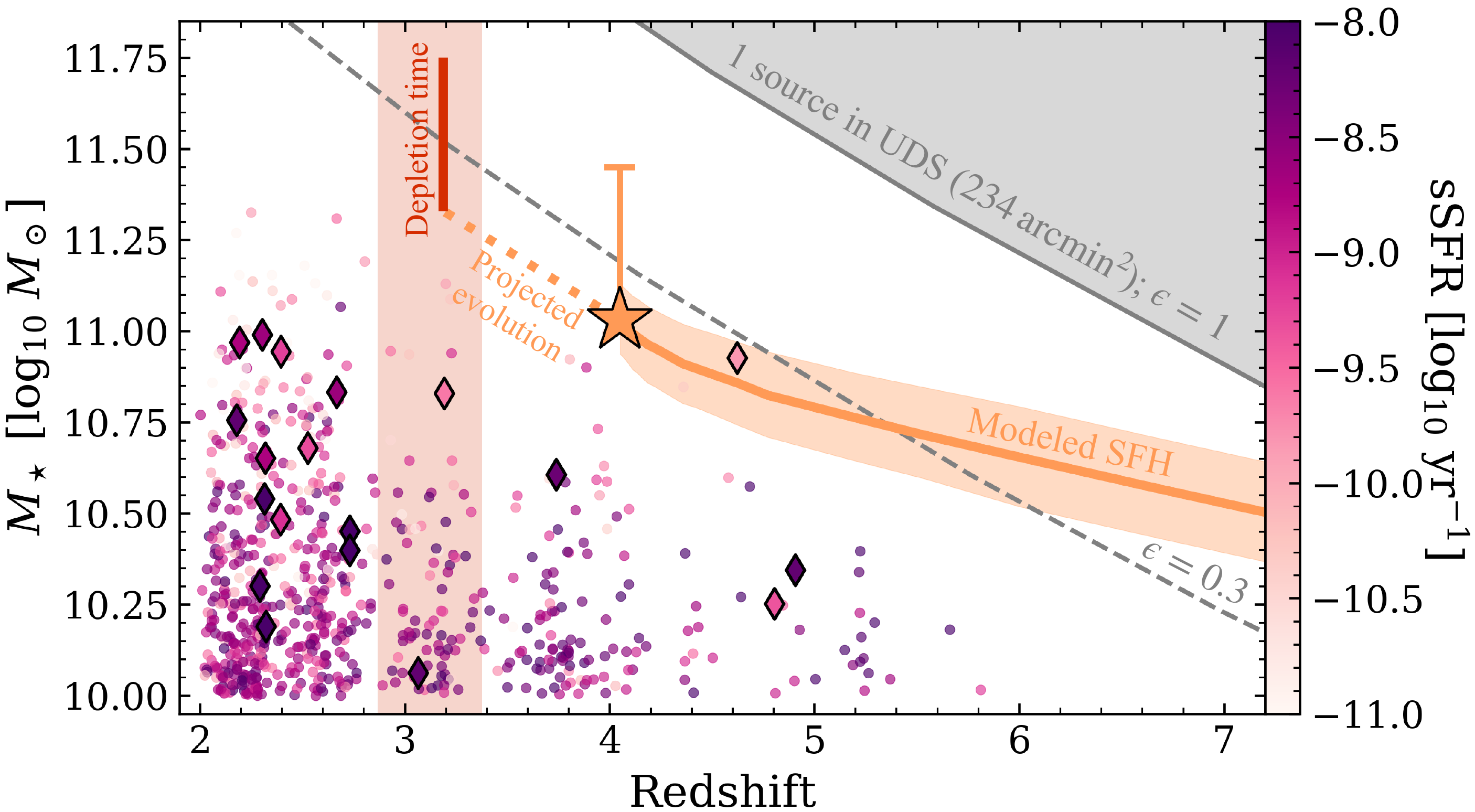}
    \caption{Mass assembly history (light orange) derived from \texttt{Prospector} resolved SED modeling, which returns the most conservative mass estimate. Given large SFH uncertainties between codes, we also mark the range of stellar mass estimates from resolved SED fitting. Taking this range of stellar masses, the red line shows the projected stellar mass and depletion time, in the case where the the full FIR-based ISM mass is converted to stellar mass assuming a constant SFR matched to the current SFR. A subset of galaxies in MINERVA UDS are shown in pink and purple, selected for $z>2$ and $M_\star>10^{10}$\Msun, and colored by specific SFR. Redshifts are spectroscopic if available (25\% of the shown sample), else photometric. SMGs with spectroscopic redshifts are highlighted as diamonds. The solid gray curve and region notes the maximum stellar mass assuming 100\% baryon-to-star conversion efficiency ($\epsilon=1$) in the MINERVA UDS volume per $\Delta z = 1$, and the dashed gray line marks the limit in the same volume but taking $\epsilon=0.3$. The source is already one of the most massive galaxies at $z\sim4$, and is expected to evolve into a very massive quiescent galaxy at $z\sim3$.}
    \label{fig:mass_assembly}
\end{figure*}

Regardless of ring origin --- or the presence of a galactic ring at all --- the galaxy is among the largest and most massive systems at its epoch. In Figure \ref{fig:mass_assembly}, we compare the mass assembly history of the source to the massive ($M_\star>10^{10}$\,\Msun) subset of $z>2$ galaxies in MINERVA UDS, bounded by the maximum stellar mass expected in the MINERVA UDS volume given varying baryonic conversion efficiencies \citep[$\epsilon$;][]{2018behroozi,2023boylankolchin}. Other spectroscopic SMGs within that subset are noted as diamonds; the galaxy is one of the most massive sources among both SMGs and the massive galaxy population as a whole. We show the range of total stellar masses we derive for the source, adopting the SFH for the most conservative mass estimate (resolved \texttt{Prospector}). Given this range, the baryonic conversion efficiency ($\epsilon$) ranges from $\sim20-40$\%.

SFHs present a common degeneracy in modeling obscured galaxies in general, as younger, more heavily obscured stellar populations have a nearly identical rest-optical SED as older, moderately obscured stellar populations \citep[e.g.][]{2011hainline,2014michalowski,2020dudz}. This degeneracy is exemplified by the nearly $\sim0.5$\,dex span in total stellar masses derived from the integrated and resolved SED models for our galaxy. In fact, the mass discrepancy only becomes apparent when the ring structure and core are treated as separate stellar populations. In their integrated \texttt{Prospector} fitting routine, \citet{2026baker} vary their SFH prior and find a range of stellar masses ($M_\star \sim 11.28-11.36$\,log$_{10}$\Msun), on the upper end of our stellar mass values. Selecting one SFH to represent the entire galaxy can limit information and potentially bias the resulting mass, especially for SMGs with a significant dust-obscuration bias \citep{2026junoli}. Still, degeneracies remain in the resolved routine: while our two resolved fits agree that at least half of the current star formation is hosted in the galaxy's outskirts, they disagree on the total SFR for these regions, and on whether the SFHs for these regions are actively bursting or are modestly post-starburst. By comparing to high-resolution ALMA data for NIRCam-observed SMGs, \citet{2025hodge} argue that the red rest-optical colors for their sample are primarily caused by dust rather than age. If RUBIES-166691 aligns with this interpretation, then its reddened SED would be better explained by the dustier, starbursting \texttt{Prospector} model, resulting in the lower total stellar mass estimate shown in Figure \ref{fig:mass_assembly}.

Despite uncertainty in the overall SFH of the galaxy, the two resolved SED fits agree that the core region experienced its starburst peak around $\sim200-600$\,Myr ago ($z\sim5-6$), with a mildly declining SFH since then. This may indicate an earlier obscured starburst phase followed by a large inflow of gas (from e.g., a collision) triggering a later, secondary burst. Whether the entire system or just the core is post-starburst creates tension: in the latter, conservative case, the mass assembly history is well within $\Lambda$CDM constraints. In the former, globally post-starburst case, an $\sim10^{11}$\,\Msun\ system at $z\sim5-6$ invokes baryon conversion efficiencies much higher than the lower-redshift norm, in line with the high efficiencies implied by UV-luminous galaxies at $z>10$ \citep[e.g.][]{2023donnan,2024casey}. In either case, given that 1) SMG stellar masses routinely occupy the top decade of the stellar mass function at all redshifts \citep{2025mckinney,2025mckay,2026smail} 2) star formation in obscured galaxies accounts for about 50\% of all stars formed since $z = 6$ \citep{2025kumar}, and 3) SMGs at $z>4$ are relatively rare \citep{2023long}, uncertainty in even a single source's stellar mass can have a significant impact on the cosmic SFR and stellar mass density \citep{2023gottumukkala}.

While the dominant SMG formation mechanism(s) remains unknown, their pathway to quiescence remains just as uncertain. SMGs at higher redshifts have been proposed as the progenitors of massive quiescent galaxies at $z\sim2-4$ \citep[e.g.][]{2002blain,2008coppin,2014simpson}, connected primarily by number density arguments. Models find the predicted (but uncertain) volume density of $z>3$ SMGs is sufficient to explain the prevalence of massive quiescent galaxies at $z > 1$ \citep{2020valentino,2023long}, and requires efficient quenching on short (few 100\,Myr) timescales. Structural clues have also been offered to link centrally-dense star-forming cores to the compact structures characteristic of quiescent galaxies. Recent joint NIRCam + ALMA analysis finds SMGs to have dust-driven wavelength-dependent morphologies and compact nuclear star formation, possibly linking these SMGs to compact quiescent galaxies later on \citep[e.g.][]{2026li,2026bodansky}. Quiescent galaxies at $3 < z < 5$ are typically very compact \citep{2024ito,2025baker}, with high stellar masses ($>10^{10.5-11}$\,\Msun) and small effective radii ($\lesssim1$\,kpc). Their progenitors are proposed to be highly star-forming galaxies with dense central cores of star formation and stellar mass, though it remains broadly unknown whether structural change occurs before, after, or coincident with quenching. Assuming a constant SFR over the FIR-estimated depletion time, RUBIES-166691 is projected to evolve into a $>10^{11}$\,\Msun\ quiescent galaxy around $z\sim3$. In order to match the compact structures of most quiescent galaxies at $z\sim3$, the source would have to undergo significant structural change in $\sim500$\,Myr, which likely requires a major merger event. If the source maintains its extended structure throughout quenching, its projected evolution is more in line with the handful of more extended ($R_e>1\,$kpc) massive quiescent galaxies observed at $z\sim2-3$ \citep[][]{2017toft,2021esdaile,2022forrest,2024deugenio,2026forrest}.

Though RUBIES-166691 is notably large compared to other spectroscopically-confirmed $z>3.5$ SMGs (Figure \ref{fig:gallery}), and hosts star formation across its extent, it does retain a fairly compact stellar mass density, comparable to the central mass densities derived from spatially resolved modeling for other SMGs at $z\sim2-4$ \citep{2026junoli}. It is also possible that some fraction of stellar mass is hidden by optically thick dust in the core \citep[as also argued by][]{2026junoli}, coincident with the ALMA emission peak; this would imply an even denser mass core than inferred. If the source is a collisional ring, the starburst and ring structure should only exist on short timescales ($\sim100$\,Myr), leading to a rapid decrease in the surface brightness of the outskirts. This offers a potential pathway to the morphological change necessary to transform the source into a compact massive quiescent galaxy at $z\sim3$. Robust spatially resolved ages and matched resolution multiband dust maps will be key to breaking the age-dust degeneracy and better constraining the formation pathway and projected descendant of RUBIES-166691.

\section{Summary}

In this paper we present integrated and resolved spectrophotometric analysis for RUBIES-166691, an optically-large SMG at $z=4.0497$. The source is unlike other SMGs at its epoch in its distribution of mass and star formation, and given its distinct structure. The galaxy is extended at all wavelengths, with $R_{\rm e}^{F444W} = 4.37\pm 0.01$\,kpc at F444W. Single Sérsic profile fitting to multiple NIRCam and MIRI bands shows significant residuals remaining in the compact core and across the outskirts along a distinct, $\sim15$\,kpc wide, clumpy ring-like structure. 

We conduct spatially resolved photometric modeling based on contiguous, color-based bins. We then perform two SED fitting procedures, which exhibit significant SFH uncertainties, leading to a range of stellar mass estimates. Both models find that the source hosts most of its star formation in the outskirts, with \texttt{Prospector} fits finding $\sim46\%$ of its total star formation in the outer blue ring and clumps, and $\sim44\%$ in an inner, dustier ring. The central core hosts $\sim35\%$ of the total stellar mass, yet contributes a smaller fraction of total star formation ($\sim8\%$), in contrast with typical SMGs which have centrally-concentrated star formation. Both integrated and resolved spectrophotometric modeling find the source has a high stellar mass for its redshift, ranging $M_\star = 11.03^{+0.10}_{-0.09}$\ log$_{10}$\Msun\ given a rising SFH in the ring, to $M_\star = 11.45^{+0.05}_{-0.03}$\ log$_{10}$\Msun\ given a post-starburst SFH in the ring. The estimated baryonic conversion efficiency for the system in the conservative case is $\sim20$\%.

We explore possible formation mechanisms for the observed structure, preferring a collisional ring scenario slightly over resonance processes. The serendipitously aligned NIRSpec slitlet allows us to extract signal from multiple regions of the galaxy (the core and two bluer clumps within the ring), enabling spatially resolved spectroscopic measurements. We identify a merger partner candidate near the source, and find a marginal kinematic offset that is more consistent with disturbed kinematics rather than ordered rotation. Along with results from spatially resolved photometric modeling, we examine the case wherein a geometrically-specific merger event triggered collisional ring formation, and find consistent dynamic properties and resolved SFHs with other collisional rings.

In order to evolve into a compact massive quiescent galaxy at $z=3$ --- the expected descendant for SMGs at this epoch --- the system would have to undergo significant structural change in $\sim500$\,Myr. This likely requires a major merger event; it is possible the galaxy is already experiencing a merger, though it remains unknown if and when the galaxy will become compact in this case. If the galaxy instead maintains its extended structure throughout quenching, its projected evolution is more in line with a disk-like quiescent galaxy.

\textit{JWST} analyses of the stellar properties of SMGs have made great strides to reconstruct their assembly histories, yet key limitations remain, even for sources like RUBIES-166691 that have exceptionally detailed data in-hand. The most troublesome bottleneck in SMG studies historically lies in redshift uncertainty: for our galaxy (and for most SMGs with \textit{JWST} coverage), this problem is resolved easily and unambiguously with \textit{JWST}/MSA spectra. NIRCam and MIRI further reveal rest-optical morphology and enable spatially-resolved SED fitting, which we have conducted with state-of-the-art non-parametric SED fitting codes and 20+ space-based bands. Despite this suite of data, the system's SFH remains largely unconstrained, leaving concerning uncertainties in the stellar mass. While we have explored the scenario wherein RUBIES-166691 experienced one or two major starburst episodes --- with the more recent burst possibly explained by a geometrically-specific merger --- the galaxy's formation mechanism and pathway to quenching cannot be determined with the current data. Perhaps the only way the assembly of this system can be understood is with resolved multiband dust emission maps and deep, spatially resolved rest-optical spectroscopy (e.g. IFU cubes) to ultimately break the dust-age degeneracy, set definitive limits on the stellar mass, and determine whether the system has ordered rotation or kinematic merger signatures. Deep, multiwavelength resolved analysis for RUBIES-166691 --- and for larger samples of $z\geq4$ SMGs --- is key to determining whether RUBIES-166691 is a unique case of efficient assembly, or if the high-$z$ SMG assembly mechanism is physically distinct from canonical SMG assembly at cosmic noon.

\begin{acknowledgments}

ORC and others at CU Boulder acknowledge that they work at an institution that sits on indigenous land. CU Boulder is located on the traditional territories and ancestral homelands of the Cheyenne, Arapaho, Ute and many other Native American nations. Their forced removal from these territories has caused devastating and lasting impacts. We pay our respects to all the American Indian and Indigenous Peoples and communities who have been or have become a part of these lands and territories in Colorado. We are grateful to be able to live, work, collaborate, and learn on this piece of Turtle Island.

The data were obtained from the Mikulski Archive for Space Telescopes at the Space Telescope Science Institute, which is operated by the Association of Universities for Research in Astronomy, Inc., under NASA contract NAS 5-03127 for \textit{JWST}. These observations are associated with programs JWST-GO-7814, JWST-GO-4233, and JWST-GO-5224. Support for program JWST-GO-7814 was provided through a grant from the Space Telescope Science Institute under NASA contract NAS5-03127. The data described here may be obtained from the MAST archive at \dataset[10.17909/cg7r-tq15]{https://archive.stsci.edu/doi/resolve/resolve.html?doi=10.17909/cg7r-tq15}.

This material is based upon work supported by the National Science Foundation Astronomy \& Astrophysics Postdoctoral Fellowship Award No. 2503202 for ORC.

IM acknowledges the support from Grant 63667 from the John Templeton Foundation. Any opinions, findings, and conclusions or recommendations expressed in this material are those of the authors and do not necessarily reflect the views of the John Templeton Foundation.

AM acknowledges support via grants 23JWGO2A13 and 23JWGO2B15 from the Canadian Space Agency (CSA) as well as support from the Yavin Family Fund.

Some of the data products presented herein were retrieved from the Dawn \textit{JWST} Archive (DJA). DJA is an initiative of the Cosmic Dawn Center (DAWN), which is funded by the Danish National Research Foundation under grant DNRF140.

This research used the facilities of the Canadian Astronomy Data Centre operated by the National Research Council of Canada with the support of the Canadian Space Agency.

\end{acknowledgments}

\begin{contribution}

ORC, NJ, and IM came up with initial research concept, and each conducted portions of the formal analysis. KAS, AM, DM, and LR provided advising and direct support with respect to the scientific narrative and analyses. ORC was responsible for generating the figures in the manuscript, writing the text, and submitting the manuscript. NJ, IM, and KS contributed subsections of the text. All other co-authors contributed to manuscript editing.

\end{contribution}

\facilities{ALMA, HST, JWST}

\software{\texttt{astropy} \citep{2013astropycollaboration,2018astropycollaboration,2022astropycollaboration}, \texttt{Prospector} \citep{2017johnson}, \texttt{EAzY} \citep{2008brammer}, \texttt{grizli} \citep{grizli}, \texttt{Jupyter} \citep{2016kluyver}, \texttt{matplotlib} \citep{2023caswell}, \texttt{MCIRSED} \citep{2022drew}, \texttt{numpy} \citep{2020harris}, \texttt{scipy} \citep{2020virtanen}, STScI JWST Calibration Pipeline \citep[\href{JWST-pipeline.readthedocs.io}{JWST-pipeline.readthedocs.io;}][]{2023rigby}}

\bibliography{refs}{}
\bibliographystyle{aasjournalv7}

\end{document}